\documentclass[letterpaper]{article}
\usepackage[preprint]{aaai2027}
\usepackage{times,helvet,courier}
\usepackage[hyphens]{url}
\usepackage{graphicx}
\usepackage{natbib}
\usepackage{caption}
\usepackage{amsmath,amssymb,amsthm}
\usepackage{algorithm}
\usepackage[noend]{algorithmic}

\newcommand{\fn}[1]{\textsc{#1}}
\newcommand{\proc}[1]{\item[]\hspace{-1.2em}\textbf{procedure} #1}
\usepackage{booktabs}
\newtheorem{theorem}{Theorem}
\newtheorem{lemma}{Lemma}

\theoremstyle{definition}
\newtheorem{definition}{Definition}

\newcommand{\topag}{top agent}
\newcommand{\law}{L(G)}
\newcommand{\ours}{EVR-PIBT}

\title{Lifelong Reachability in Multi-Agent Path Finding for All Maps through Empty Vertex Routing}
\author{Manit Agarwal}
\affiliations{Independent Researcher\\
manit.agarwal21@gmail.com}

\begin{document}
\maketitle

\begin{abstract}

In lifelong multi-agent path finding, agents on a shared graph must continuously reach 
new goals without colliding. Priority Inheritance with Backtracking (PIBT) is a fast 
planner used inside many solvers, and guarantees 
reachability on graphs without bridges. However, most benchmark 
maps have dead ends and narrow passages, where PIBT can stall indefinitely. 
We introduce EVR-PIBT, and prove that it brings every agent to every goal 
on any connected graph $G$ with at least $L(G)$ empty vertices. With fewer, no 
method can guarantee this. $L(G)$ depends only on the map. It is the most empty 
vertices any passage needs for agents to get past each other. When a passage is 
blocked, EVR-PIBT routes empty vertices into it to draw blocking agents out.
We prove this always succeeds. Over 10,000 
steps on seven maps, EVR-PIBT never stalled, while PIBT 
stalled in 10 of 14 settings, LaCAM in 5 of 12 and RHCR in 11 of 14. Including six larger maps 
with 10,000 agents, it matched or exceeded PIBT's throughput in all 20 settings, at a median 
of 1.12 times its computation. Against LaCAM, throughput was higher in 9 of 12 settings 
at about 1/100th the computation cost, and never below 85\%.
\end{abstract}

\begin{links}
    \link{Code and data}{https://github.com/manitistaken/evr-pibt}
\end{links}

\section{Introduction}
The lifelong multi-agent path finding problem~\cite{MaLKK17,LiRHCR21} aims to route agents from 
distinct starting positions on a shared graph to their 
goals indefinitely, with a new assigned goal whenever the 
previous one is completed. The standard applications include
routing fleets of robots in warehouses and game worlds~\cite{WurmanDM08,MaGames17}. 
Priority Inheritance with Backtracking (PIBT)~\cite{OkumuraPIBT22} is a
standard solver integrated in many methods~\cite{JiangWPPL24,ZhangGGO24,JiangSILLM25} for this 
problem due to its low computation time and reachability 
guarantee on maps without bridges. 
The key idea in PIBT is to assign priorities to agents so 
that the top agent can push other agents aside to reach 
its goal, with the top priority cycling through each agent. On maps without bridges,
these push chains always allow the highest priority agent to move one step
closer to its goal at every step. Combined with its low computation cost, it produces
valid, progressing plans at every step preventing indefinite waiting or livelocks. 
However, many real maps have single-vertex passages and dead ends, where PIBT's guarantee fails.
Here, agents often end up in a livelock because of push chains failing by reaching a dead end, and
eventually the jam keeps growing until progress stops (Figure~\ref{fig:time}).
Thus, an algorithm that can extend PIBT's guarantee to all maps with enough empty vertices
is necessary to achieve general lifelong reachability. 
While complete algorithms exist, such as those of \citet{DiNezzaPFB26}
and Push and Rotate~\cite{deWildeMW14} that prove one-shot
reachability, the challenge remains to extend this for the lifelong setting, while
still preserving PIBT's speed and throughput performance. 

Since PIBT already guarantees reachability for bridgeless maps, the difficulty
lies in the passages connected only by bridge edges.
Routing through a passage is difficult because the passage needs to be vacated 
before an agent can traverse it to the other side, and this evacuation can
temporarily move the agent away from its goal or make it wait. Methods like PIBT
that guarantee progress at every step usually fail at this threshold. To clear a 
passage and move across it, a specific combination of backtracking, waiting and 
evacuating is required for both the crossing and blocking agents, which is difficult
to recognise and achieve through purely local rules. Thus, we define a 
rearrangement operation that can route the highest priority agent through these 
passages successfully. We route the top agent to a parking vertex to wait and then 
route empty vertices into the passage to evacuate it. We show that enough empty vertices
always exist if the map itself has lifelong reachability, and coupled with a guard, we 
show that the rearrangement operation is always successful for the top agent.

We introduce \ours{}, a method that uses
empty vertex routing to provably route the top agent to its
goal, ensuring lifelong progress. We show that a graph has lifelong reachability
if and only if the number of empty vertices $E \ge L(G)$, where $L(G)$ is a function
that depends only on the map's structure. We derive a count from $L(G)$ which
is used in guiding the rearrangement procedure at passages, and prove that \ours{}
guarantees reachability. The guard we introduce only restricts agents around the passage,
so other agents can keep moving independently towards their goals which some one-shot solvers
restrict. We compare \ours{} with PIBT, a lifelong LaCAM variant~\cite{AritaOkumura26} and RHCR~\cite{LiRHCR21} across maps and densities,
and show that \ours{} stalls in none of its settings while other methods stall in at least 40\%
of their settings. Further, \ours{} is comparable or above PIBT in throughput in all settings, 
and above LaCAM in 9 of 12 settings while being at least 85\% of its throughput in the other settings.
\ours{} only uses a median of 1.12 times PIBT's compute. So, it is a better alternative to
PIBT that mostly preserves its compute advantage, while extending the reachability 
guarantee and matching or increasing throughput.

\section{Related Work}

The earliest related work is pebble motion theory, which asks whether agents on a graph can be moved from one arrangement to
another~\cite{KornhauserMS84}. Yu and Rus~\citeyearpar{YuRus15} extend this and add rotations on cycles with
synchronous movement like in \ours{}, and give a linear-time feasibility test. Dhar et al.~\citeyearpar{DharNPHK26} 
decide by an algorithm whether every arrangement can be reached from every other. These works are concerned with finding
a valid sequence of moves from one predetermined configuration to another, but do not extend
it to a lifelong setting with new goals and online planning.
Push and Rotate~\cite{deWildeMW14} on the other hand provides a complete procedure for one-shot
MAPF instances with at least two empty vertices. Closest to our reachability law, Di Nezza et
al.~\citeyearpar{DiNezzaPFB26} give the exact number of empty vertices that any one agent needs to reach one target.
They introduce PS-MAPF, a variant of one-shot MAPF. Their polynomial-time
complete algorithm works offline and routes the tasked agents one at a time, while their faster algorithm moves
agents together but is not complete. $L(G)$ defined below equals the largest such number over all start 
and goal pairs, so $L(G)$ empty vertices are always enough for any agent to reach any goal.

Similar problems have appeared in other fields under different constraints. 
In trapped-ion quantum computers~\cite{SchoenbergerHBW25}, ions
must visit a shared processing zone in a given order. Further, junctions can only be crossed
by one ion chain at a time. In packet routing on chips~\cite{FallinCM11}, packets cannot wait, 
equivalent to adding a constraint that agents must keep moving. Importantly, methods similar to PIBT that
guarantee reachability existed in this field before it was introduced~\cite{FallinCM11}.

Prior work has also attempted to extend PIBT's guarantee to maps with bridges.
Fujitani et al.~\citeyearpar{FujitaniYMS22} give agents a temporary priority to leave
dead ends. Their guarantee covers finitely many tasks on graphs with one biconnected main
area and trees attached to it. Matsui~\citeyearpar{Matsui25} adds swap tasks to PIBT for a
biconnected area with dead-end aisles, and leaves graphs with other bridges to future work.
MACGA+PIBT~\cite{PertzovskySZF25} uses an idea similar to ours. It evacuates a corridor
with multi-step plans before an agent crosses it, and otherwise uses PIBT. Its reachability
result assumes more empty vertices than the length of the longest corridor, and its proof
requires the top agent to start outside a corridor. Such a corridor can run through several
junctions, so its length is never below $L(G)$ and can be much larger. It was evaluated on
one-shot instances only.

Other methods rely on search for one-shot guarantees or on restricted instances. LaCAM~\cite{OkumuraLaCAM23}
searches over the positions of all agents, using PIBT to generate the next ones. It is
complete for one-shot MAPF, but needs more computation, and its lifelong
version~\cite{AritaOkumura26} loses this guarantee due to its limited search horizon. 
RHCR~\cite{LiRHCR21} resolves collisions only within a short window and
replans repeatedly, so it can get stuck. WinC-MAPF~\cite{VeerapaneniSLL25} makes such
windowed planners complete, but only for one-shot instances. Token
passing~\cite{MaLKK17} completes finitely many tasks on well-formed instances, which restrict
where agents may rest and where tasks may be placed. To our knowledge, no earlier one-step
planner guarantees lifelong reachability on every connected graph with $E\ge L(G)$.

\section{Reachability}
\paragraph{Lifelong MAPF.}
Let $G = (V, E_G)$ be a connected undirected graph and
$\{a_1, \dots, a_n\}$ be the agents with distinct starting positions
$S = (s_1, \dots, s_n)$, where each agent occupies exactly one vertex. Then
$E = |V| - n$ is the number of empty vertices, where $n \le |V|$. Let
$\pi_i[t] \in V$ be the position of agent $a_i$ at time step $t$, with
$\pi_i[0] = s_i$. The MAPF problem involves routing these $n$ agents
efficiently to their goals $\mathcal{G} = (g_1, \dots, g_n)$ under two
constraints. First, in each time step an agent can only move to a neighbouring
vertex or wait at its current vertex:
$\pi_i[t+1] \in N(\pi_i[t]) \cup \{\pi_i[t]\}$, where $N(v)$ is the set of
neighbours of $v$. Second, for any
$i \neq j$, agents $a_i$ and $a_j$ cannot occupy the same vertex,
$\pi_i[t] \neq \pi_j[t]$, or swap positions across an edge,
$\neg(\pi_i[t] = \pi_j[t+1] \land \pi_i[t+1] = \pi_j[t])$. However, an agent may enter a vertex whose occupant leaves it in
the same step through a different edge, so lines of agents can move synchronously,
and agents can cycle on a loop of at least three vertices at once (rotation).
Goals may be any vertices, and an agent reaches $g_i$ when it stands on it.
In the lifelong variant of MAPF, each agent $a_i$, upon reaching its goal
$g_i$, immediately receives a new goal $g_i'$, where new goals may be chosen
randomly or by an adversarial or beneficial policy. The aim in lifelong MAPF
is to find a policy that maximises throughput, the number of goals
reached per step, without leaving any agent stuck indefinitely.

\begin{definition}[Lifelong Reachability]\label{def:reach}
A graph $G$ with $n$ agents has \emph{lifelong reachability} if, from every start
configuration and for every sequence of goals, some sequence of moves allows each agent to reach each goal it
receives in a finite number of steps.
\end{definition}

\begin{figure}[t]
\centering
\includegraphics{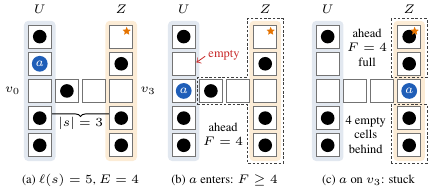}
\caption{Theorem~\ref{thm:lower} with $|s|=3$ between two junctions that are
not loop vertices ($\ell(s)=5$) and $E=4$. (a) $a$ behind the passage, its goal
(star) beyond it. (b) Entering $v_0$ leaves a vertex of $U$ empty, so
$F\ge 4$. (c) On $v_3$, the $F=4$ agents ahead fill $Z\setminus\{v_3\}$.}
\label{fig:law}
\end{figure}

Lifelong reachability depends only on the graph and the number of empty vertices. With
synchronous rotations, every graph in which each edge lies on a cycle has lifelong reachability,
even with no empty vertices~\cite{OkumuraPIBT22,YuRus15,DiNezzaPFB26}.
Depending on the number of empty vertices, this guarantee may fail on graphs with bridges,
where a \emph{bridge} is an edge whose removal disconnects $G$, equivalently an
edge that lies on no cycle. Let
$\mathcal{S}(G)$ be the set of maximal paths of bridges whose internal vertices
have degree two. Each such path $s=(v_0,\dots,v_m)$ is a \emph{passage} with
$|s|=m$ edges. Its $m-1$ internal vertices have degree two, and its ends $v_0$ and
$v_m$ belong to it (so the edge from each end into the passage is itself a
bridge, counted in $|s|$). Agents cannot pass each other inside passages.
A \emph{dead end} is a vertex with exactly one neighbour. A \emph{junction}
is a vertex with at least three neighbours. A \emph{loop vertex} is a vertex
that lies on a cycle of $G$. So, each passage ends at a dead end or a junction 
which may be a loop vertex.
For a passage $s$, let $j(s)$ count its ends that are junctions but not 
loop vertices, and define $\ell(s)=|s|+j(s)$. Then: 
\begin{equation}\label{eq:empty-law}
  L(G) = \max\bigl(\{0\} \cup \{\ell(s) : s \in \mathcal{S}(G)\}\bigr)
\end{equation}
Crossing a passage needs one empty vertex for each of its edges, and one more at each 
end that is a junction but not a loop vertex, so that an agent can step aside there (Figure~\ref{fig:law}).
We show that $G$ has lifelong reachability if and only if $E \ge L(G)$, and 
call this condition the \emph{reachability law}. Theorem~\ref{thm:lower}
below proves necessity, and our policy proves sufficiency (Theorem~\ref{thm:sufficiency},
Section~\ref{sec:guarantee}). \citet{DiNezzaPFB26} give the same condition for one
agent and goal in the one-shot setting, while $L(G)$ uses the hardest passage of the 
whole graph for lifelong reachability.

\begin{lemma}[Crossing a bridge]\label{lem:cross}
Let $\{x,y\}$ be a bridge, and let $X$ and $Y$ be the parts of $G$ without this
edge that contain $x$ and $y$. If an agent moves from $x$ to $y$ in some step,
then $X$ has an empty vertex after the step, and $Y$ had an empty vertex before
it.
\end{lemma}
\begin{proof}
No edge other than $\{x,y\}$ joins $X$ and $Y$. In this step, the agent on $x$
is the only one that moves from $x$ to $y$, and no agent moves from $y$ to $x$,
since the two would swap positions. So $X$ holds one agent fewer after the step
and $Y$ one more. A part with $k$ vertices holds at most $k$ agents, so $X$
holds at most $|X|-1$ agents after the step, and $Y$ held at most $|Y|-1$ before
it.
\end{proof}

\begin{theorem}[Reachability law]\label{thm:lower}
If $E < L(G)$, then $G$ does not have lifelong reachability. There exist a start
configuration, an agent $a$ and a goal such that no sequence of moves
brings $a$ to its goal.
\end{theorem}
\begin{proof}
Since $L(G)>E\ge 0$, a passage $s=(v_0,\dots,v_m)$ with $m=|s|$ and $\ell(s)=L(G)$ exists.
Removing the bridge $\{v_0,v_1\}$ from $G$ leaves a part $U$
containing $v_0$, and removing $\{v_{m-1},v_m\}$ leaves a part $Z$ containing
$v_m$ (Figure~\ref{fig:law}a). Let $j_0=1$ if $v_0$ is a junction but not a loop
vertex and $j_0=0$ otherwise, and similarly define $j_m$ for $v_m$. Then
$\ell(s)=m+j_0+j_m$. Place an agent $a$ on $v_0$ if $v_0$ is a dead end and on
any vertex of $U\setminus\{v_0\}$ otherwise. The
goal of $a$ is $v_m$ if $j_m=0$, and any vertex of $Z\setminus\{v_m\}$ if
$j_m=1$. While $a$ is on a passage vertex $v_i$, the vertices of
$\{v_{i+1},\dots,v_m\}\cup Z$ are considered \emph{ahead} of $a$, and $F$
is the number of other agents on them.

\emph{(i) $F$ is constant while $a$ stays on the passage.} 
The vertex of $a$ separates the vertices ahead of it from the rest, 
so another agent changes sides only by swapping with $a$, which is forbidden, 
or by rotating with $a$ on a cycle through its vertex. 
Of the passage vertices, only $v_0$ and $v_m$ can lie on a cycle. 
When $a$ is on $v_0$, a rotation moves it into $U$ and off the passage, and $v_m$ lies on a
cycle only when it is the goal.

\emph{(ii) Whenever $a$ enters the passage, $F\ge m+|Z|-E-1+j_0$}
(Figure~\ref{fig:law}b). There are $n-1=|U|+|Z|-E+m-2$ agents on the map
other than $a$. When $a$
is on $v_0$, those not ahead of it are in $U\setminus\{v_0\}$, which has
$|U|-1$ vertices, so $F\ge(n-1)-(|U|-1)=m+|Z|-E-1$. This is the bound when
$j_0=0$; then $a$ starts on a dead end $v_0$, or may enter a loop vertex $v_0$ by
rotating, which leaves no vertex empty. If $j_0=1$, $v_0$ lies on no cycle, so
every edge at $v_0$ is a bridge, and $a$ enters $v_0$ from some
$x\in U\setminus\{v_0\}$ across the bridge $\{x,v_0\}$. The part $X$ containing
$x$ lies in $U\setminus\{v_0\}$, since it does not contain $v_0$ and the rest of
$G$ is reached from it only through $v_0$. By Lemma~\ref{lem:cross},
$U\setminus\{v_0\}$ has an empty vertex after the step, so at most $|U|-2$ other
agents are not ahead of $a$, and $F\ge m+|Z|-E$.

\emph{(iii) Reaching the goal needs $F\le|Z|-1-j_m$} (Figure~\ref{fig:law}c).
Before $a$ first reaches its goal, it must step from the passage onto $v_m$ if
$j_m=0$, or from $v_m$ into $Z\setminus\{v_m\}$ if $j_m=1$. This step crosses
a bridge $\{x,y\}$ with $a$ on $x$: the edge $\{v_{m-1},v_m\}$ if $j_m=0$, and
an edge at $v_m$ if $j_m=1$, which is a bridge since $v_m$ lies on no cycle. The
part $Y$ containing $y$ is $Z$ if $j_m=0$ and lies in $Z\setminus\{v_m\}$ if
$j_m=1$. Just before the step, the other agents ahead of $a$ are on these
$|Z|-j_m$ vertices, and by Lemma~\ref{lem:cross} one of them is empty, so
$F\le|Z|-1-j_m$.

Until this step, $a$ is in $U$ or on the passage, and it enters the passage only
from $U$ or starts on it. By (i) and (ii),
$m+|Z|-E-1+j_0\le F\le|Z|-1-j_m$, so $E\ge m+j_0+j_m=L(G)$, a contradiction.
\end{proof}
The proof allows any moves, so no policy can avoid this, even one that knows all
goals in advance. The lower bound also applies to one-shot MAPF, where some 
instances have no solution when $E<L(G)$.

\section{Method}
In this section we discuss the overall concept of the method, then present the
pseudocode and implementation details.

\subsection{Concept}\label{sec:concept}
PIBT~\cite{OkumuraPIBT22} guarantees lifelong reachability on graphs where
every edge lies on a cycle. It resolves conflicts by initially assigning unique priorities
to all agents that increase by one every step and reset only when an agent reaches its goal. It 
fails on graphs with bridges because they contain one-cell wide passages and dead ends, 
where simply pushing agents can fail because these push chains terminate at dead ends.
The solution there is backtracking, but the huge number of arrangements make it difficult
to achieve this reliably through a local rule. In \ours{}, we inherit PIBT fully while 
adding a metric to determine when an agent cannot move across the current passage because
enough space does not exist to reach its goal (Eq.~\ref{eq:k}).
Then, the blocking agents are evacuated through empty vertex routing to break the jam. 
Thus, \ours{} deviates from PIBT only in graphs with bridges while matching it exactly on the rest. 

\begin{figure}[t]
\centering
\includegraphics{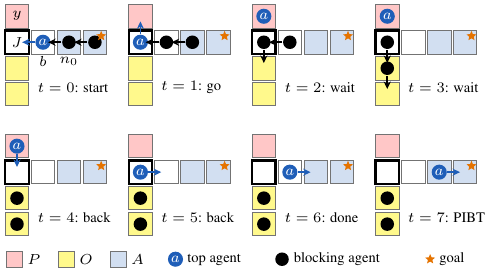}
\caption{One round of \ours{} with $E=\law=4$ and $k=2$. Arrows show the moves of the next step.}
\label{fig:method}
\end{figure}

At every step, if the next traversed edge of the highest priority agent (the \topag{}) is not a bridge, a PIBT 
move always exists and brings it closer to its goal. Otherwise, we calculate the number of empty
vertices ahead of it. A rearrangement operation called a round is only initiated if pushing 
cannot bring that agent to its goal or cross the current passage, verified by the available space 
in that part. The round proceeds in three steps (Figure~\ref{fig:method}). First, we search for and select a junction, a cell with at 
least three edges, so that the agent can park on one of its neighbours while the other two carry the evacuating
agents coming out of the passage and into another part of the graph. We show that
such a junction always exists, or that the agent can move at least one step closer to its goal. Then, 
the agent moves towards this junction while other evacuating agents follow it.
It enters its designated parking spot and waits while the train of agents behind it keep moving out
into the other branches. We show that enough empty space exists to accommodate all these agents
($E\ge\law$, Eq.~\ref{eq:empty-law}, Lemma~\ref{lem:count}), and use empty vertex routing to ensure this procedure is successful.
When the corridor is clear, the agent walks back until it reaches its original spot and the round 
concludes. 

Since a round always ends with fewer blocking agents, when $E\ge\law$ the highest priority agent always
reaches its goal. Then, with every agent reaching highest priority in finite steps, lifelong 
reachability is achieved. To ensure the movements of other agents do not hinder the plan
within rounds, a guard is introduced that prevents these agents from interfering in the passage. This
is similar to PIBT's priority inheritance during pushing, except here the agents pushed, the empty 
vertices and the corridor in question all receive the highest priority that other agents cannot interfere
with. However, all other movements are free allowing unaffected agents to keep moving towards their goals. 

\subsection{Rearrangement}\label{sec:rearrangement}
Let $E(X)$ be the number of empty vertices in a
vertex set $X$, so that $E = E(V)$. Let the \topag{} $a_i$ stand at
$b = \pi_i[t] \neq g_i$, and let $n_0$ be the next vertex on a shortest path
from $b$ to $g_i$, where ties are broken by a fixed rule (the guarantee holds
for any rule). The \emph{part ahead} $A$ is the set of vertices reachable from
$n_0$ in $G$ without passing through $b$. 
The \emph{route} $R$ is the path from $n_0$ to
the goal $g_i$ or the end of the passage, whichever comes first. 
Let $k$ be the number of agents that must leave $A$ before the \topag{} can walk
along $R$:
\begin{equation}\label{eq:k}
k = |R| - E(A)
\end{equation}
where $|R|$ is the number of vertices of $R$ including $n_0$. If $(b, n_0)$ is not a 
bridge, then there is no passage and $k=0$.  
Since $E(A) = |A| - N_A$, we have $k = N_A - (|A| - |R|)$, where $N_A$ is the
number of agents in $A$. If $k \le 0$, there are enough empty vertices for the
\topag{} to walk along $R$ by pushing alone, and no rearrangement is needed.

If $k \ge 1$, the \topag{} chooses a junction $J \notin A$ (possibly $J=b$)
and a parking vertex $y\in N(J)$ outside $A$. The \emph{parking branch} $P$ is
the component of $G-J$ that contains $y$, and the \emph{other branches} $O$ are
the union of the components of $G-J$ that contain neither $n_0$ nor $y$. So $O$
contains neither $b$ nor the way from $b$ to $J$, and $P$ and $O$ meet the rest
of $G$ only at $J$. If $J$ lies on a loop, one component of $G-J$ may contain
two or more neighbours of $J$; it is still one branch.

The count $p(J, y)$ is the number of agents this round can pass, and it depends on
$k$, the empty vertices of $P$ and $O$, and the agents on the way of $a_i$ to $J$.
If $P$ contains $n_0$, the candidate is discarded: $P$ would then contain $A$, and
its empty vertices are not room outside $A$. The
\emph{way} $W$ is a shortest path from $b$ to $J$, and $a_W$ is the number of
other agents on $W$ and ahead of $a_i$. So, at the start of the round, $a_W$ counts
every other agent on $W$. The counts below mirror the reachability law (Eq.~\ref{eq:empty-law}) term
by term, and Lemma~\ref{lem:count} explains how.
If $y$ is the only neighbour of $J$ in $P$ and $J\ne b$,
\begin{equation}\label{eq:p-tree}
 p(J,y)=\max\{0,\min\{k,\ |O|,\ E(P)+E(O)-1-a_W\}\}.
\end{equation}
If $P$ contains two or more neighbours of $J$, that is, a loop through $J$ (also
when $J=b$),
\begin{equation}\label{eq:p-loop}
 p(J,y)=\max\{0,\min\{k,\ E(P)+E(O)-a_W\}\}.
\end{equation}
If $y$ is the only neighbour of $J$ in $P$ and $J=b$,
\begin{equation}\label{eq:p-at-b}
 p(b,y)=\begin{cases}
   \min\{k,E(O)\}, & E(P)>0,\\
   0, & E(P)=0.
 \end{cases}
\end{equation}
A round with $p\ge 1$ lowers $k$ by at least one (Lemma~\ref{lem:round}), and such
a candidate exists whenever $k\ge 1$, $E\ge L(G)$ and $A$ has no empty vertex (Lemma~\ref{lem:count}).
Each round has three stages (Figure~\ref{fig:method}). 
In \emph{go}, $a_i$ moves to its parking vertex $y$. 
If $y$ is occupied, it routes an empty vertex there before stepping onto $J$. At the same
time, if $O$ has fewer than $p(J,y)$ empty vertices, and $P$ has no loop through $J$, $a_i$ routes them from $P$ 
to $O$. Then any agents on its path $W$ are pushed into empty vertices of $P$ or $O$, and it walks to $y$.
Upon reaching $y$, it \emph{waits} while $p(J,y)$ agents leave $A$ through $b$ and along $W$
into $O$, or, if $P$ holds a loop through $J$, into $P$ by rotating around it.
Evacuation is performed through empty vertex routing where empty vertices are routed
into $A$ while the agents inside evacuate. The wait ends when $W$ is empty
and either $k=0$ or $p$ agents of $A$ have passed into $P$ or $O$, or after a final pass by rotation.
Moving an empty vertex shifts the group of agents in its path in the opposite direction.
This creates a pulling phenomenon that allows the agents in $A$ to vacate it.
In \emph{back}, $a_i$ walks back along $W$ to $b$, pushing any agent that
stands in its way back into $A$. The round ends with $a_i$ on $b$ and $k$ lowered by
at least one (Lemma~\ref{lem:round}).

\emph{Guard.}\label{par:guard} From the first step of a round until $a_i$ is back on $b$:
(i) an agent enters a vertex of $W$ or $y$ only by the action of $a_i$;
(ii) an agent standing on $J$ moves only by the action of $a_i$; and
(iii) $a_i$ moves only by its own steps or by empty-vertex routing it performs,
so no other agent pushes it. All other moves are free. The action of $a_i$ is
decided and claimed first in each step, and no other agent enters a vertex it
has claimed.

Algorithm~\ref{alg:top} gives the procedure for one step of \ours{}. The \topag{} plans first, and every other agent
then plans by PIBT, where the guard only removes some moves from its choices. \fn{Route} is the empty-vertex
routing used in every stage. It empties a vertex $u$ by moving each agent between $u$ and the nearest
empty vertex by one vertex synchronously. If no such path avoids $a_i$, then $J$ and $y$ lie on a loop
with no empty vertex, while $a_i$ is on one of them and $u$ is the other vertex. So, all agents on the
loop, including $a_i$, can rotate along it. Without a loop, the count $p(J,y)$ leaves
enough room and a path always exists (Lemma~\ref{lem:round}). \fn{Follow} moves the agents behind a
freed vertex of $W$ synchronously for quicker evacuation.

\begin{algorithm}[!t]
\caption{\ours{} (one step)}
\label{alg:top}
\small
\begin{algorithmic}[1]
\REQUIRE positions $\pi_j[t]$, goals $g_j$, priorities, round $\mathit{stage}$
\ENSURE positions $\pi_j[t+1]$
\STATE update goals and priorities
\STATE $\pi_j[t+1]\gets\bot$ for every agent $a_j$ \COMMENT{not planned yet}
\FOR{every agent $a_j$ in decreasing order of priority}
  \STATE \textbf{if} $\pi_j[t+1]\ne\bot$ \textbf{then continue} \COMMENT{already pushed}
  \STATE \textbf{if} $a_j$ is the \topag{} \textbf{then} \fn{TopAgent}$(a_j)$
  \STATE \textbf{else} \fn{PIBT}$(a_j)$, where no agent makes a \fn{Guarded} move
\ENDFOR
\proc{\fn{TopAgent}$(a_i)$}
\IF{$\mathit{stage}=\mathit{none}$}
  \STATE $b\gets\pi_i[t]$; compute $n_0$, $A$ and $k$ \COMMENT{Eq.~\ref{eq:k}}
  \IF{$n_0$ is occupied, $k\ge1$ and some $p(J,y)\ge1$}
    \STATE take the nearest such $J$, then $y$ with the largest $p$
    \STATE fix $W$, $P$, $O$, $p$ for the round; $\mathit{stage}\gets\mathit{go}$
  \ELSE
    \STATE \fn{PIBT}$(a_i)$ \COMMENT{push or rotate, no round needed}
    \STATE \textbf{return}
  \ENDIF
\ENDIF
\STATE $\pi_i[t+1]\gets\pi_i[t]$
\IF{$\mathit{stage}=\mathit{go}$}
  \STATE $X\gets$ vertices of $W$ ahead of $a_i$, then $y$; $v\gets$ first of $X$
  \IF{an agent stands on $X$}
    \STATE $u\gets y$ if occupied, else first occupied vertex of $X$
    \STATE \fn{Route}$(u,\,P\setminus\{y\},\,O)$ \COMMENT{clear the way}
  \ELSIF{$v\ne J$ or $E(O)\ge p$ or $P$ has a loop through $J$}
    \STATE $\pi_i[t+1]\gets v$; \fn{Follow}$(\pi_i[t])$ \COMMENT{walk}
    \STATE \textbf{if} $b$ is freed and fewer than $p$ agents have left $A$ \textbf{then} the agent on $n_0$ moves to $b$
  \ENDIF
  \IF{$J\in X$ is empty, $E(O)<p$ and $P$ has no loop through $J$}
    \STATE the agent in $O$ nearest to $J$ moves one vertex toward $J$, unless this meets a move above \COMMENT{room from $P$ to $O$}
  \ENDIF
  \STATE \textbf{if} $\pi_i[t+1]=y$ \textbf{then} $\mathit{stage}\gets\mathit{wait}$
\ELSIF{$\mathit{stage}=\mathit{wait}$}
  \IF{$J$ is occupied}
    \STATE \fn{Route}$(J,\,O\cup P)$; \fn{Follow}$(J)$ \COMMENT{an agent passes}
  \ELSE
    \STATE $a_m\gets$ agent on $W\cup A$ nearest to $J$
    \STATE $\pi_m[t+1]\gets$ next vertex toward $J$; \fn{Follow}$(\pi_m[t])$ \COMMENT{pull}
  \ENDIF
  \IF{$\pi_i[t+1]=J$, or in $\pi[t+1]$ no agent is on $W$ and ($k=0$ or $p$ agents of $A$ have passed)}
    \STATE $\mathit{stage}\gets\mathit{back}$
  \ENDIF
\ELSE[$\mathit{stage}=\mathit{back}$]
  \STATE $v\gets$ next vertex on $W$ toward $b$
  \STATE \fn{Route}$(v,\,V)$; $\pi_i[t+1]\gets v$
\ENDIF
\STATE \textbf{if} $\mathit{stage}=\mathit{back}$ and $\pi_i[t+1]=b$ \textbf{then} $\mathit{stage}\gets\mathit{none}$
\proc{\fn{Route}$(u,X_1,X_2)$ \COMMENT{empty $u$; $X_2$ is optional}}
\STATE \textbf{if} $u$ is empty \textbf{then return}
\STATE $Q\gets$ shortest path from $u$ to an empty vertex of $X_1$, else of $X_2$, that avoids $a_i$
\STATE \textbf{if} $Q$ exists \textbf{then} the agents on $Q$ before its first empty vertex move one vertex along $Q$
\STATE \textbf{else} rotate the loop through $\pi_i[t]$ and $u$, $a_i$ onto $u$ \COMMENT{loop is full}
\proc{\fn{Follow}$(v)$ \COMMENT{$v\in W$}}
\STATE \textbf{if} no agent is on $v$ in $\pi[t+1]$ \textbf{then} the unbroken line of agents behind $v$ on $W$ moves one vertex toward $J$
\proc{\fn{Guarded}$(a_m,v)$ \COMMENT{may $a_m$ not move to $v$?}}
\STATE \textbf{return} $\mathit{stage}\ne\mathit{none}$, $v\ne\pi_m[t]$ and ($v\in W\cup\{y\}$ or $\pi_m[t]=J$ or $v=\pi_i[t]$) \COMMENT{(i), (ii), (iii)}
\end{algorithmic}
\end{algorithm}
When $a_i$ reaches $g_i$, its priority is reset as in PIBT, and the agent that
has waited longest becomes the \topag{}. Section~\ref{sec:guarantee} proves that
every agent then reaches every goal when $E\ge L(G)$.

\section{Proof}
\label{sec:guarantee}
We prove reachability by showing that the tuple $\Psi=(d,k)$ decreases until
$d=0$, where $d=\mathrm{dist}(b,g_i)$. We show that the distance $d$ always decreases outside a
round, and each round ends at the same position with a smaller $k$ through four lemmas.
First, we show that $k$ cannot
rise while the \topag{} remains at $b$ outside a round (Lemma~\ref{lem:seal}),
and that when a round is required, either one is available or the \topag{} can
push forward (Lemma~\ref{lem:count}). Then we prove
that every round ends with the top agent at $b$ and a strictly lower $k$
irrespective of the other agents' actions (Lemma~\ref{lem:round}). At a
fixed $b$, the \topag{} can repeat rounds while $k$ is positive. Since
each round lowers $k$, it eventually reduces to zero, while sealing prevents it from rising between rounds. Once
the \topag{} can advance, its distance decreases through PIBT moves similar to 
outside rounds. Thus, the \topag{} always reaches its goal (Lemma~\ref{lem:turn}).
Since every agent eventually becomes the \topag{}, reachability follows
(Theorem~\ref{thm:sufficiency}).

\begin{lemma}[Sealing]\label{lem:seal}
If $\{b, n_0\}$ is a bridge, then while $a_i$ remains on $b$ outside a round,
$k$ remains unchanged.
\end{lemma}
\begin{proof}
While $a_i$ stays on $b$, it separates the part ahead $A$ from the part behind.
$A$ and $R$ are constant for this period since they depend only on $b$ and $g_i$. As in the
proof of Lemma~\ref{lem:cross}, the bridge $\{b,n_0\}$ is the only edge between
$A$ and the rest of $G$, so an agent enters or leaves $A$ only by moving between
$b$ and $n_0$. No agent moves across $\{b, n_0\}$, since $a_i$ stays there. 
Hence $N_A$ and $k=N_A-(|A|-|R|)$ are constant (Eq.~\ref{eq:k}).
\end{proof}

\begin{figure}[t]
\centering
\includegraphics{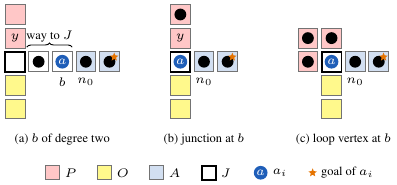}
\caption{The junction $J$ used in Lemma~\ref{lem:count}, at the moment a round
starts. The \topag{} $a_i$ is blue and stands on $b$; its goal is the star. The
legend gives the branches $P$ and $O$ at $J$ and the part ahead $A$; $y$ is the
parking vertex. (a)~$b$ has degree two: $J$ is the end of the passage $s$ behind $b$,
reached along the way. (b)~$b$ is a junction but not a loop vertex, so $J=b$:
$a_i$ parks on $y$, the extra vertex the reachability law grants ($j=1$; $E(P)>0$ in
Eq.~\ref{eq:p-at-b}), and agents leaving $A$ pass through $J$ into $O$. (c)~$b$
is a loop vertex, so $J=b$ and no extra empty vertex is needed for parking ($j=0$): agents
leaving $A$ pass $a_i$ by rotating around the loop. Panels (b) and (c) also show
what happens at $J$ in case (a).}
\label{fig:cases}
\end{figure}

\begin{lemma}[Coverage]\label{lem:count}
Let $E \ge \law$, let $n_0$ be taken, $\{b,n_0\}$ a bridge and $k \ge 1$. Then
some candidate $(J,y)$ has $p(J,y)\ge 1$, or $A$ has an empty vertex.
\end{lemma}
\begin{proof}
The reachability law (Eq.~\ref{eq:empty-law}) states that one empty vertex must
exist for each edge in the passage and one more for each end that
is a junction but not a loop vertex. They are needed to clear
the passage and at junctions where an agent must step
aside for rearrangement. The count spends this room in the same way. 
It is the minimum of the number of agents to be removed $k$, the maximum
capacity of the other branches $|O|$, and the empty vertices available in the parking
and other branches. The available space also takes into account the presence
of loops and the number of agents already occupying the way to the parking space.
At a junction, an additional vertex is required for the agent to step
aside, while a loop can accommodate
and pass agents purely through rotation. This is reflected through $j(s)$ in 
(Eq.~\ref{eq:empty-law}) and $-1$ in Eq.~\ref{eq:p-tree}. 

By Eq.~\ref{eq:k}, $A$ holds $E(A)=|R|-k$ empty vertices, fewer than the $|R|$ that $R$ needs
since $k\ge1$, so the rest must come from outside $A$. Each case below demonstrates routing
of the $E$ empty vertices based on $b$'s degree.
Let $s$ be the passage containing $\{b,n_0\}$. It has at least $|R|$
edges beyond $b$, since $R$ ends at the end of the passage at the farthest. 
For an end $X$ of a passage, let $j_X=1$ if $X$ is a junction
but not a loop vertex, and $j_X=0$ otherwise.

\emph{$b$ is a dead end.} Nothing lies behind $b$: every other vertex is in $A$,
so
\[
E(A)=E\ge\ell(s)\ge|R| ,
\]
that is, $k\le 0$. This case does not occur.

\emph{$b$ has degree two.} $b$ lies inside a passage (Figure~\ref{fig:cases}a), the part ahead 
$A$ contains the route, and behind it is a stretch of the same passage that ends at some vertex $X$.
We show that $X$ is a junction that enables the agents ahead to evacuate.

Since $b$ has degree two and $\{b, n_0\}$ is a bridge, $b$ lies on no cycle. 
So its other edge is a bridge too and $b$ is an inner vertex of $s$.
Let $X$ be the end of $s$ behind $b$, and $d$ its distance from $b$. The passage
has $d$ edges behind $b$ and at least $|R|$ ahead of it, so $|s|\ge d+|R|$, and
its end $X$ adds $j_X$ to $\ell(s)$. Since $E\ge L(G)\ge\ell(s)$,
\begin{equation}\label{eq:cov-law}
E \ge d + |R| + j_X .
\end{equation}
That is, $d$ empty vertices are required to clear the way back to $X$, $|R|$ for
the route ahead, and $j_X$ to park at $X$.

$X$ is not a dead end. If it were, the vertices outside $A$ would be $b$ and the $d$ vertices 
behind it. Since $b$ is occupied, at most $d$ empty vertices lie outside $A$. Then
\[
E(A)\ge E-d\ge(d+|R|)-d=|R| ,
\]
that is, $k\le 0$. This means a round is not
required, contrary to the assumption $k\ge 1$.

So $X$ is a junction. Then let $J=X$. Besides $A$, the empty vertices
lie in three places: on the way $W$ from $b$ to $J$, in the parking
branch $P$, and in the other branches $O$. The way $W$ has $d-a_W$ empty vertices, 
where $a_W$ is the number of other agents on it. So, for every neighbour $y$ of $J$ off $s$,
\begin{equation}\label{eq:cov-room}
E = (|R|-k) + (d-a_W) + E(P) + E(O).
\end{equation}
Rearranging gives
\begin{equation}\label{eq:cov-diff}
E(P)+E(O)-a_W = (E-|R|-d) + k .
\end{equation}
The left side is the room that can be used for evacuation and the bracketed part
on the right is the
room outside $A$ beyond what the route and the way need. Eq.~\ref{eq:cov-law}
decides its sign.

If $J$ is not a loop vertex, then $j_J=1$. Eq.~\ref{eq:cov-law} gives
$E-|R|-d\ge1$, and Eq.~\ref{eq:cov-diff} gives
\[
E(P)+E(O)-1-a_W \ge k .
\]
After paying one vertex to park $a_i$ on $y$ (Figure~\ref{fig:cases}b), there is still room for all $k$
agents. Eq.~\ref{eq:p-tree} also needs $|O|\ge1$. Since $J$ has at least three neighbours and lies on no
cycle, these neighbours lie in different components of $G-J$. One leads back to $b$, another is $y$,
and a third lies in $O$. So $|O|\ge 1$, and
$p(J,y)=\min\{k,|O|,E(P)+E(O)-1-a_W\}\ge1$.

If $J$ is a loop vertex, then $j_J=0$. Eq.~\ref{eq:cov-law} then gives
$E-|R|-d\ge 0$, and Eq.~\ref{eq:cov-diff} gives
\[
E(P)+E(O)-a_W\ge k .
\]
There is no
spare empty vertex for parking, and none is required. Formally, take $y$ on a cycle through $J$. Since
it avoids the bridges of $s$, it lies off $s$, and $P$ contains it. The
agents leaving $A$ pass $a_i$ by going around this loop (Figure~\ref{fig:cases}c), so
$p(J,y)=\min\{k,E(P)+E(O)-a_W\}=k\ge 1$ (Eq.~\ref{eq:p-loop}).

\emph{$b$ is a junction.} So the whole passage lies in the part ahead $A$, and $b$ is where
agents can perform the rearrangement. Since $b$ has at least three neighbours, it is an end of $s$. Take $J=b$, 
then $a_W=0$ and $W = \{b\}$. As in the degree-two case, let $P$ be the parking 
branch and let $O$ contain the other branches, so
\[
E = (|R|-k) + E(P) + E(O).
\]

If $b$ is a loop vertex, then $j_b=0$, and the reachability law gives $E\ge\ell(s)\ge|R|$, so
\[
E(P)+E(O)=E-|R|+k\ge k .
\]
Take $y$ on a cycle through $b$. The cycle avoids the bridge
$\{b,n_0\}$, so it lies outside $A$. As before, the agents pass around the loop,
and $p(b,y)=\min\{k,E(P)+E(O)\}=k\ge1$ (Eq.~\ref{eq:p-loop}).

If $b$ is not a loop vertex, then $j_b=1$, and the reachability law gives $E\ge\ell(s)\ge|R|+j_b=|R|+1$, and
\[
E(P)+E(O)\ge k+1\ge 2 ,
\]
so at least two empty vertices lie outside $A$.
Since $b$ lies on
no cycle, its neighbours outside $A$ lie in different branches. A round at $b$
needs room in two branches: one in $P$, for $a_i$ to park in, and one in $O$, to
receive the agents leaving $A$. If two branches hold empty vertices, choose $y$
in one of them, so that $E(P)\ge1$, and the other lies in $O$, so that
$E(O)\ge1$. Then $p(b,y)=\min\{k,E(O)\}\ge1$ (Eq.~\ref{eq:p-at-b}).

\emph{$b$ is a junction, not a loop vertex, and one branch holds all the room.}
Let a single branch $B$ hold all the empty vertices outside $A$. There is room,
but all of it lies down one branch. Since $b$ is a junction, parking in $B$ would 
leave $O$ without room while also blocking the route for empty vertices to reach other branches
($E(O)=0$, so $p(b,y)=0$). Parking in any other branch also fails since $E(O)=0$. 
In this case, $a_i$ looks for a junction inside $B$
for parking that allows empty vertices to move past it. Below, we show
that such a junction exists.

If $A$ has an empty vertex, $a_i$ can push forward into $A$
instead of starting a round and the lemma holds (Algorithm~\ref{alg:top}). So let $A$ be full. Then
$E(A)=0$, and every empty vertex lies in $B$. 

Since $b$ lies on no cycle, the edge from $b$ into $B$ is a bridge, and it starts
a passage $s'$. Let $l'$ be its number of edges and $J_1$ its far end. Its near
end $b$ is a junction but not a loop vertex, so $\ell(s')=l'+1+j_{J_1}$, and
\[
E \ge l'+1+j_{J_1}.
\]
$J_1$ is not a dead end. If it were, $B$  would have only $l'$ vertices, 
which cannot hold $E\ge l'+1$ empty vertices.

So $J_1$ is a junction. Let $J=J_1$, with way $W=s'$. All empty vertices lie in
$B$, which consists of the $l'$ vertices of the way after $b$, of which $l'-a_W$
are empty, and the branches of $J_1$ off $s'$, which make up $P$ and $O$. So
\[
E = (l'-a_W) + E(P) + E(O).
\]
If $J_1$ is not a loop vertex, then $E\ge l'+2$. So
\[
E(P)+E(O)-1-a_W=E-l'-1\ge1 .
\]
Since $J_1$ is a junction on no cycle, 
it splits $G-J_1$ into at least two components not connected to $s'$, so $|O|\ge1$, and $p\ge1$
(Eq.~\ref{eq:p-tree}). If $J_1$ is a loop vertex, then $E\ge l'+1$. So
\[
E(P)+E(O)-a_W=E-l'\ge 1 ,
\]
and with $y$ on a cycle through $J_1$, $p\ge1$
(Eq.~\ref{eq:p-loop}). Here $p$ may be smaller than $k$, but the round can pass at least
one agent. That is enough, since every round lowers $k$
(Lemma~\ref{lem:round}).

The cases cover every vertex $b$: a dead end, a vertex of degree two, or a
junction that is a loop vertex, or is not one and has room in two branches or in
one. In each, some candidate has $p\ge1$, or $A$ has an empty vertex.
\end{proof}

\begin{lemma}[One round]\label{lem:round}
Let $a_i$ start a round at $(J, y)$ with $p \ge 1$ and $k = k_0 \ge 1$. Let the other
agents move by any rule that obeys the guard (Section~\ref{sec:rearrangement}). 
Then the round ends within $O(n|V|)$ steps with $a_i$ on $b$ and
$k \le k_0 - 1$.
\end{lemma}
\begin{proof}
The $k$ agents that must leave $A$ during the round are called \emph{train agents}, and 
a train agent has \emph{passed} once it enters $P$ or $O$. We show that the $k$ 
always reduces after a round composed of three stages (go, wait and back) as long
as the guard is followed.

Moving an agent by one vertex moves an empty vertex by one vertex the other way, so
a sequence of moves always exists that transports an empty vertex to the destination. 
When $a_i$ routes an empty vertex to a target, the nearest empty vertex moves at least
one vertex closer to the target in every step. In effect, this acts like a PIBT push chain 
from the target to the empty vertex, in which every agent on the chain moves one vertex 
toward the empty vertex. Other agents cannot undo this, since the
action of $a_i$ is decided and claimed first and no other agent enters a vertex it has
claimed. Routing one empty vertex takes at most $|V|$ steps and each stage needs at most
$n$ such empty vertices. Therefore, a round takes $O(n|V|)$ steps.

\emph{Go.} In this stage $a_i$ walks from $b$ to $J$ along $W$ and parks on $y$,
pushing the agents on its way into $P$ or $O$. It also routes empty vertices from 
$P$ to $O$ if required, until $E(O)\ge p$, so $O$ has room for $p$ agents. 
The stage ends with $a_i$ on $y$. Every agent on $W$ is a train agent except 
in the loop case, where a rotation can move another agent onto $J$.

$a_i$ moves as follows. First, $a_i$ attempts to move along $W$ to $J$ by pushing agents on the way.
If no room exists on $W$ up to $J$, the push continues into empty vertices of $P$ or $O$. 
If $P$ holds a loop through $J$ and pushing fails, $a_i$ rotates
the agents around the loop, itself included. If $y$ is taken, $a_i$ first routes
an empty vertex to it before stepping onto $J$. If $P$ has none, this empty 
vertex comes from $O$ through $J$. Then $a_i$ steps onto $J$ and onto $y$.
When $a_i$ moves along $W$, it also pulls the agents behind it, and while fewer than
$p$ have left $A$, the agent on $n_0$ steps onto $b$ when $b$ empties. 
So the train agents move synchronously for quicker rearrangement.

$a_i$ follows two rules in this stage. First, it never pushes an agent onto a vertex of
$W$ behind it. Its pushes are made in the other direction, along $W$ or through $J$
leading into $P$ or $O$. With G1, the only agents on $W$ behind
$a_i$ are the train agents pulled out of $A$ by $a_i$, and in the loop case the agent
that the parking rotation moves onto $J$. Second, when $P$ has no loop through
$J$, $a_i$ keeps room in $O$ for the train. Once $a_i$ parks on $y$, it blocks
the only way from $J$ into $P$, so the $p$ train agents can only go into $O$.
This needs $E(O)\ge p$ when $a_i$ parks. So $a_i$ pushes an agent on its way into
$O$ only while $E(O)>p$, and otherwise into $P$. If $E(O)<p$, $a_i$ stops next to $J$ and
routes empty vertices from $P$ into $O$ until $E(O)\ge p$.

To count the room for the train agents, let $\Phi = E(P)+E(O)-a_W$ be the room left in $P$ and $O$,
once every agent on $W$ is pushed into them. If $P$ has no loop through $J$, then
$\Phi\ge p+1$ at the start (Eqs.~\ref{eq:p-tree} and~\ref{eq:p-at-b}). If it has one,
$\Phi\ge p$ (Eq.~\ref{eq:p-loop}). $\Phi$ never falls during go until $a_i$ parks, 
which uses one vertex. Routing an empty vertex between 
$P$ and $O$ moves agents through $J$, which lies on $W$. Each agent that
leaves $W$ fills at most one empty vertex of $P$ or $O$ and also lowers $a_W$
by one, while the reverse step increases both by one. 
Other agents cannot put an agent on $W$ or change $E(P)$ and $E(O)$, so $\Phi$ 
never falls due to the actions of other agents (G1, G3).

So, the moves by $a_i$ are always successful. A push through $J$ always finds
an empty vertex in $P$ or $O$ to push into, since $\Phi\ge p$.
When $P$ has no loop through $J$, $\Phi\ge p+1$ means enough room exists for the train agents
after $a_i$ takes one vertex to park on $y$. $P$ always has enough 
empty vertices to raise $E(O)$ to $p$, since $\Phi\ge p+1$ gives $E(P)\ge p-E(O)+1+a_W$.
If instead $E(P) = 0$, then $E(O) \ge p+1+ a_W$, so routing an empty vertex from $O$ to $y$
keeps $E(O)\ge p$.

\emph{Wait.} $a_i$ stays on $y$ while train agents leave $A$. It ends when the corridor
is empty and either $p$ agents have passed or $k=0$. In the loop case it can also end after a pass
with rotation.
In each step, the first rule that applies is used:
\begin{enumerate}
\item The agent that stands on $J$ passes into $O$ (or, in the
loop case, into $P$) while the line behind it moves one vertex toward $J$. In the loop case,
the agent that the parking rotation moves onto $J$ moves first but is not considered a pass.
\item Fewer than $p$ agents have passed, but $J$ is empty. Then the nearest train
agent moves one step towards $J$. This includes
when $W$ is empty but $k\ge1$, so agents from $A$ move towards $n_0$.
\end{enumerate}

When $P$ has no loop through $J$ (also when $J=b$), $O$ holds at least $p$
empty vertices when wait starts (by go and by Eq.~\ref{eq:p-at-b}), and at most $p$
agents can pass in that round (Eq.~\ref{eq:p-tree} and Eq.~\ref{eq:p-at-b}). Further, $E(O)$ can change only 
through the actions of $a_i$ (G3). So, every train agent finds room in $O$. 
When $P$ holds a loop through $J$, $\Phi\ge p$. Here, one vertex is used for parking
leaving $p-1$ passes. If the room runs out while a train agent stands on $J$,
every vertex of the loop is taken, so
$a_i$ rotates the loop and moves that agent into $P$ while $a_i$ moves back to $J$.
Wait ends when $a_i$ steps back onto $J$. Each pass needs at most $|W|$ advances, 
one empty vertex routing and at most $|A|$ pull moves, so wait takes $O(p|V|)$ steps.

\emph{Back.} $a_i$ walks back along $W$ to $b$ pushing train agents on its way back
into $A$. By the guard, only train agents can stand in its way (G1), and each is pushed 
toward an empty vertex in $A$ (G2). This takes at most $|W|$ steps.

The guard has
four consequences.

\emph{(G1) The corridor is restricted.} Only pushes by $a_i$ put agents on the corridor
$C=W\cup\{y\}$, and the agent on $J$ leaves only when pushed by $a_i$ (guard (i) and (ii)).

\emph{(G2) $A$ is sealed.} $A$ is entered from $G$ only through the edge $\{b, n_0\}$ with $b \in W$. 
$a_i$ only pushes train agents back into $A$ (Back). Since only train agents entered or left $A$ by guard (i), 
it has enough empty vertices to accommodate the train agents outside it.

\emph{(G3) The branches are sealed.} $P$ and $O$ meet the rest of $G$ only at
$J$. By the guard (i) and (ii), no other agent crosses $J$, so $E(P)$ and $E(O)$ change only
through $a_i$.

\emph{(G4) Passes are permanent.} An agent leaves $P$ or $O$ only through $J$, and this
can only occur through the actions of $a_i$ (guard (i)). After the go stage, $a_i$ never
moves agents from $P$ or $O$ onto $J$, except for itself. In wait, routing empty vertices towards $J$ pushes 
the other agents deeper into their branch and back doesn't affect $P$ or $O$. Thus, a 
train agent that has entered $P$ or $O$ cannot leave it.

\emph{End.} At least one agent has passed, or $k=0$. Passes are permanent (G4), and
pushing a train agent back into $A$ does not undo a pass. So $k \le k_0 - 1$.
\end{proof}

\begin{lemma}[A turn ends]\label{lem:turn}
If $E \ge \law$, the \topag{} reaches its goal within $O(n^2|V|^2)$ steps, 
irrespective of the actions of other agents under the guard.
\end{lemma}
\begin{proof}
Let $\Psi = (\mathrm{dist}(b, g_i), k)$, compared in this order, with $k = 0$ if
$\{b, n_0\}$ is not a bridge, where $n_0$ is the next step towards its goal. 
Before reaching its goal, $a_i$ stays the highest priority
agent (Section~\ref{sec:concept}). 
Outside a round, $a_i$ claims $n_0$ first and other agents are pushed to accommodate it.
When a push fails, $\{b, n_0\}$ is a bridge and $A$ is full, otherwise agents can rotate
around a loop or a push can end in an empty vertex of $A$ instead of failing.
Then $k = |R|\ge 1$. So, a round has already started.
After every round, $a_i$ stands on $b$ with a smaller $k$
(Lemma~\ref{lem:round}), and between rounds $k$ does not rise
(Lemma~\ref{lem:seal}). If $n_0$ is taken, $\{b,n_0\}$ is
a bridge and $k\ge1$, a round exists or $A$ has an empty vertex
(Lemma~\ref{lem:count}). 
So $\Psi$ falls with every action or round, which gives at most $(|V|+1)(n + 1)$ of
them, each lasting $O(n|V|)$ steps.
\end{proof}

\begin{theorem}[\ours{}]\label{thm:sufficiency}
Let $G$ be a connected graph with $E \ge \law$. Under \ours{}, from every start
configuration and for every sequence of goals, every agent reaches every goal it
receives within a number of steps that is polynomial in $|V|$ and does not depend
on the goals. Thus, \ours{} guarantees lifelong reachability over $G$.
\end{theorem}
\begin{proof}
Take any agent $X$, and call the time an agent spends as the \topag{} its \emph{turn}.
Priorities are unique, so at most $n-1$ agents rank above $X$, and no agent below $X$
outranks it before $X$ arrives (Section~\ref{sec:concept}). The order changes only when
an agent reaches its goal, which drops that agent below $X$. Each turn ends with the
\topag{} reaching its goal (Lemma~\ref{lem:turn}), so $X$ becomes the \topag{} within
$n-1$ turns, and it reaches its goal at the end of its own turn. Each turn is bounded
by Lemma~\ref{lem:turn}, irrespective of the goals, so $X$ arrives within $n$ times
that bound.
\end{proof}
With Theorem~\ref{thm:lower}, a connected graph $G$ has lifelong reachability if
and only if $E \ge L(G)$.

\section{Evaluation}\label{sec:experiments}
While the proof establishes reachability guarantees, this section evaluates performance on real maps.
We first show that the reachability law in Eq.~\ref{eq:empty-law} is exact. PIBT, LaCAM and RHCR can stall on
maps with bridges, while \ours{} never stalls. Then we compare throughput and find that \ours{} performs
better than or exactly equal to PIBT in every setting. Further, we show that it catches up to search-based 
solvers while using little compute. Finally, we run \ours{} on large
city and game maps with 10,000 agents, a scale at which lifelong solvers take a long time to run~\cite{JiangWPPL24} and reachability is hard to
guarantee. \ours{} keeps PIBT's speed and serves every agent, while PIBT leaves agents
without a goal on every map with bridges.

\paragraph{Setup.}
\emph{Small graphs.} We generate a dataset of 236 small graphs (stars, cycles with
tails, grids), 653 trees of 8 to 34 vertices and five hand-built graphs with long passages
for evaluating the guarantee (Appendix~\ref{app:setup}). On each graph
we set $E=\law+c$ with $c\in\{-1,0,1,2\}$, place the agents at random, and draw each agent's goals in one
of two ways: \emph{random} (uniform over the vertices) and \emph{adversarial} (each next goal lies
across the hardest passage, as in the proof of Theorem~\ref{thm:lower}). 
We do 70,980 runs each for \ours{} and PIBT with 53,100 runs having $c\ge 0$,
each lasting $T=5{,}000$ steps (Appendix~\ref{app:setup}). Each method runs 10 random seeds per
graph, goal type and $c$. On these graphs, we report the percentage 
of agents that reach no goal in the whole run, and the longest time an agent waits for a goal.
Results are reported as $a / b$, where $a$ is the result for random goals and $b$ for adversarial.

\emph{Benchmark maps.} We use seven grids of the MovingAI benchmark~\cite{SternEtAl19} and report throughput
at two densities (agents per free cell): a middle one and the highest we ran. We run 20 random seeds per map 
and density for \ours{} and PIBT. Additionally, we evaluate \ours{} and PIBT on six large 
maps with 10,000 agents with five seeds per map. All runs last
$T=10{,}000$ steps. A run \emph{stalls} when no agent reaches a goal in its last 1,000 steps.
\emph{Baselines.} We compare with PIBT~\cite{OkumuraPIBT22}, Lifelong LaCAM~\cite{AritaOkumura26} without guidance (horizon 10,
10~s per step) and RHCR~\cite{LiRHCR21} with PBS~\cite{MaPBS19} (window 10, replanning every 5 steps, 10~s per call; Appendix~\ref{app:setup}).
Since running LaCAM and RHCR is computationally expensive, they are run only on a subset of configurations.
On small graphs, we run 25 simulations on randomly chosen graphs per value of $c$ and goal type, for all four values of $c$. On the benchmark maps, 
3 random seeds per grid and density are run while these methods were not run on the large maps. Additionally,
we run 10 seeds per graph and goal type for the five hard, hand-built graphs  at $c=0$ but with a 600~s planning window. 
\emph{Hardware.} All solvers are written in C++ and run on one thread. PIBT and \ours{} ran on
an Intel Core i7-12650H laptop for the small graphs and the seven grids. LaCAM, RHCR and all runs with
10,000 agents ran on Kaggle cloud notebooks (Intel Xeon CPU at 2.20~GHz, 2 cores). 
LaCAM and RHCR were capped at 30 minutes on small graphs, 4 hours on benchmark maps and 1.5 hours
on the hand-built maps.

\subsection{Reachability Is Exact}
With $E\ge\law$, \ours{} served every agent in all 53,100 runs, for both goal types
(Table~\ref{tab:slack}a). No agent waited more than 1,815 steps 
for a goal, and 1,203 steps if the hand-built graphs are excluded.
With one empty vertex fewer, \ours{} left 69/97\% of the agents
without a single goal and PIBT 83/98\%. LaCAM performed better with 56/97\% of the agents unserved, while
RHCR was worse with 93/99.5\%. With \ours{}, every agent reached at least one goal in only 6\% of runs, even
with random goals at $c=-1$. This means an agent-goal pair that required rearrangement across the hardest
passage occurred through random goals in 94\% of runs. Even in the other 6\% of runs, some agent waited at 
least 4,761 of the 5,000 steps for a goal. 

While Theorem~\ref{thm:lower} predicts unreachability for adversarial
goals at $c=-1$, the results show that random goals also leave most agents stuck.

Even with two extra empty vertices over the reachability law, no other solver served every agent in every run
(Table~\ref{tab:slack}b). At $c=0$, PIBT left 73/95\% of the agents without a goal, LaCAM
15/64\% and RHCR 82/96\%. At $c=2$, this was still 56/85\%, 5/43\% and 62/82\% for PIBT, LaCAM and RHCR respectively.
Across runs, PIBT clearly increased the percentage of agents reaching goals with rising $c$, but runs with all agents
served increased much more slowly. At $c=2$, PIBT left at least one agent unserved in 84/96\% of the runs 
(Table~\ref{tab:slack}b), while LaCAM distributed progress much more evenly with only 20--44/60--80\% of runs that deny one agent. 
On the hand-built graphs, LaCAM and RHCR left 65--70/96--97\% of
the agents without a goal, despite having 600~s per planning call. So more planning did not help on the hard maps. 
Without its horizon, LaCAM used its full 10~s on almost every step and reached only about 140 steps in
30 minutes. In those 140 steps, it left 70/86\% of the agents without a goal at $c=0$ and 48/79\% at $c=2$.

\begin{table}[t]
\centering\small
\caption{(a) Percentage of agents that reached no goal in the whole run ($T=5{,}000$ steps),
averaged over runs. (b) Percentage of runs in which at least one agent reached no goal.
Random / adversarial goals.}
\setlength{\tabcolsep}{2pt}
\begin{tabular}{@{}lccccc@{}}
\toprule
 & \multicolumn{4}{c}{Small graphs} & Hand-built \\
\cmidrule(lr){2-5}\cmidrule(l){6-6}
 & $c=-1$ & $c=0$ & $c=1$ & $c=2$ & $c=0$ \\
\midrule
\multicolumn{6}{@{}l}{(a) \emph{Agents that reached no goal}} \\
\ours{}                   & 69 / 97 & \textbf{0 / 0} & \textbf{0 / 0} & \textbf{0 / 0} & \textbf{0 / 0} \\
PIBT                      & 83 / 98 & 73 / 95 & 65 / 91 & 56 / 85 & 64 / 96 \\
LaCAM                     & 56 / 97$^\ast$ & 15 / 64$^\ast$ & 9 / 56$^\ast$ & 5 / 43$^\ast$ & 65 / 96$^\dagger$ \\
RHCR                      & 93 / 99.5$^\ast$ & 82 / 96$^\ast$ & 73 / 82$^\ast$ & 62 / 82$^\ast$ & 70 / 97 \\
\midrule
\multicolumn{6}{@{}l}{(b) \emph{Runs in which at least one agent reached no goal}} \\
\ours{}                   & 94 / 100 & \textbf{0 / 0} & \textbf{0 / 0} & \textbf{0 / 0} & \textbf{0 / 0} \\
PIBT                      & 99 / 100 & 94 / 99 & 90 / 98 & 84 / 96 & 98 / 100 \\
LaCAM                     & 100 / 100$^\ast$ & 44 / 80$^\ast$ & 24 / 80$^\ast$ & 20 / 60$^\ast$ & 100 / 100$^\dagger$ \\
RHCR                      & 100 / 100$^\ast$ & 96 / 100$^\ast$ & 96 / 88$^\ast$ & 80 / 100$^\ast$ & 100 / 100 \\
\bottomrule
\end{tabular}
\par\smallskip
\parbox{\linewidth}{\footnotesize\raggedright
$^\ast$Runs stopped by the 30-minute cap (LaCAM 25 of 200, RHCR 73 of 200) are counted over the steps reached.
$^\dagger$From the 93 of 100 runs that gave a result.}
\label{tab:slack}
\end{table}

\begin{table*}[t]
\centering\small
\caption{Throughput (goals per step over 10,000 steps, mean over runs) at a middle and the
highest density on each grid.}
\setlength{\tabcolsep}{4pt}
\begin{tabular}{@{}lr@{\hspace{10pt}}rrrrr@{\hspace{10pt}}rrrrr@{}}
\toprule
 & & \multicolumn{5}{c}{middle density} & \multicolumn{5}{c}{highest density} \\
\cmidrule(lr){3-7}\cmidrule(l){8-12}
Grid & dead ends & dens. & PIBT & LaCAM & RHCR & \ours{} & dens. & PIBT & LaCAM & RHCR & \ours{} \\
\midrule
warehouse-10-20-10-2-1 & 0    & 18\% & \textbf{5.45} & 1.30$^\dagger$ & 0.03$^{\ast\dagger}$ & \textbf{5.45} & 70\% & \textbf{2.81} & -- & $<$0.01$^{\ast\dagger}$ & \textbf{2.81} \\
maze-32-32-4           & 3.8  & 13\% & 0.23$^\dagger$ & \textbf{0.79} & 0.04$^\dagger$ & 0.76 & 51\% & 0.17$^\dagger$ & 0.18 & 0.01$^{\ast\dagger}$ & \textbf{0.42} \\
room-64-64-8           & 4.3  & 12\% & 1.44 & \textbf{1.62} & 0.03$^{\ast\dagger}$ & 1.49 & 46\% & 0.76$^\dagger$ & 1.02 & $<$0.01$^{\ast\dagger}$ & \textbf{1.33} \\
maze-32-32-2           & 6.0  & 15\% & 0.28$^\dagger$ & 0.47$^\dagger$ & 0.08$^\dagger$ & \textbf{1.25} & 60\% & 0.07$^\dagger$ & 0.12$^\dagger$ & $<$0.01$^\ast$ & \textbf{0.86} \\
den312d                & 9.0  & 12\% & 1.79 & \textbf{2.73} & 0.05$^{\ast\dagger}$ & 2.35 & 49\% & 0.66$^\dagger$ & 1.38 & $<$0.01$^{\ast\dagger}$ & \textbf{2.40} \\
random-32-32-20        & 24.4 & 12\% & 0.14$^\dagger$ & 1.09 & \textbf{4.22} & 3.57 & 49\% & 0.15$^\dagger$ & 0.42$^\dagger$ & 0.06$^{\ast\dagger}$ & \textbf{5.49} \\
maze-128-128-1 (tree)  & 92.2 & 18\% & 0.08$^\dagger$ & 0.17$^\dagger$ & $<$0.01$^{\ast\dagger}$ & \textbf{0.36} & 73\% & 0.02$^\dagger$ & -- & $<$0.01$^\ast$ & \textbf{0.07} \\
\bottomrule
\end{tabular}
\par\smallskip
\parbox{\textwidth}{\footnotesize\raggedright
$^\ast$Runs stopped by the 4-hour cap, counted over the steps reached.
$^\dagger$At least 80\% of the runs stalled.
A dash marks a setting with no result within 4 hours.}
\label{tab:throughput}
\end{table*}

\subsection{Throughput}
Every map in our evaluation has dead ends except the two warehouse maps, which have no bridges. Over the whole
benchmark, 24 of the 33 maps have bridges, so PIBT's own map condition fails on them
(Table~\ref{tab:law}). Yet $\law$ is at most 11 on every city and game map and at most
66 on any map (maze-128-128-1). So the guarantee holds up to a density of at least 97.8\% on
every map of the benchmark. Every setting we ran had at least 259 empty vertices beyond $\law$.

Table~\ref{tab:throughput} gives the throughput on the seven grids. On the warehouse map,
\ours{} matches PIBT exactly since no bridge exists and a round is never initiated.
Where PIBT did not stall (Table~\ref{tab:throughput}),
\ours{} was equal or up to 31\% higher. In the other ten settings it reached 1.7 to over 30 times
PIBT's throughput after 10,000 steps, and this gap keeps growing towards the end of the run.

\begin{figure*}[t]
\centering
\includegraphics[width=\textwidth]{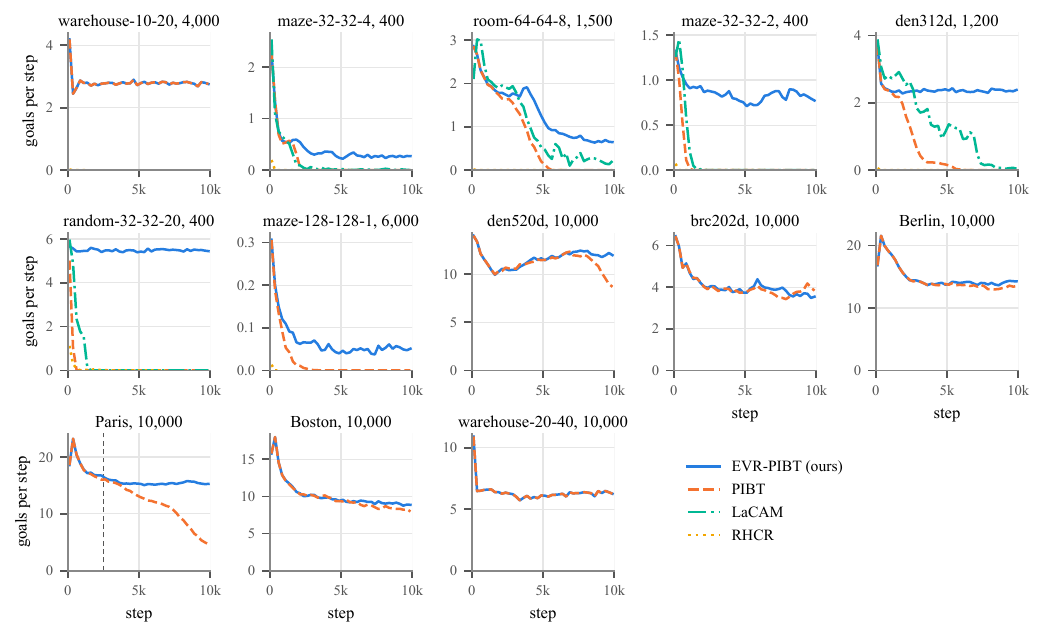}
\caption{Goals reached per step over a run, in windows of 250 steps, mean over runs. The title of
each panel gives the map and the number of agents. On the six large maps only PIBT and \ours{}
were run. The dashed line on Paris\_1\_256 marks step 2,500.}
\label{fig:time}
\end{figure*}

PIBT stalled in 10 of 14 settings, LaCAM in 5 of 12 and RHCR in 11 of 14 (Table~\ref{tab:throughput}).
One of LaCAM's five stalls was on warehouse-10-20-10-2-1, which has no bridges, and was due to a swap operation in LaCAM$^*$~\cite{OkumuraLaCAMstar23} (Appendix~\ref{app:setup}).
At the highest density, PIBT stalled on all maps except the warehouse and RHCR on five of the seven, 
while LaCAM stalled only on maze-32-32-2 and random-32-32-20. However, LaCAM's throughput was falling
at the end in 4 of the 7 settings where it did not stall, indicating a late collapse. \ours{} served every agent except on the
tree (5,361 of 6,000 not served, PIBT 5,790) and never stalled. Its throughput
still fell over the run on room-64-64-8 (2.5 to 0.7 goals per step), maze-32-32-4 and maze-128-128-1,
yet it mostly stabilised and never reduced to zero (Figure~\ref{fig:time}).
Against LaCAM, \ours{} performed better in every setting at the highest density, 
and on 4 of the 7 grids at the middle density, which include the three grids where LaCAM
stalled. RHCR was best in only one setting, random-32-32-20 at the middle density. \ours{} never fell
below 85\% of LaCAM's throughput, while at the highest density LaCAM reached only 8\% to 77\% of
\ours{}'s throughput.

\begin{figure}[t]
\centering
\includegraphics[width=\linewidth]{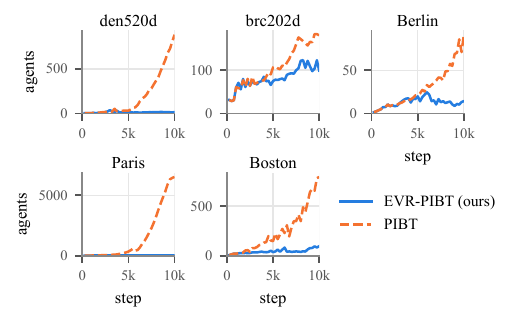}
\caption{Agents that had not moved for 100 steps, counted at the end of each 250-step window,
mean over five runs with 10,000 agents. On warehouse-20-40-10-2-1 the count was zero for both
methods throughout.}
\label{fig:standing}
\end{figure}

With 10,000 agents on six large maps, PIBT failed slowly. On Paris\_1\_256 its throughput was 18.2
goals per step over the first 2,500 steps, equal to \ours{}'s 18.3, but fell to 7.1 in the last
quarter while \ours{} held 15.5. This slow decline signals a growing jam that eventually leads to a complete
halt in progress (Figure~\ref{fig:standing}). Three of PIBT's five runs showed similar signs of collapse, with 82, 
6 and 0 goals in their last 250 steps against a median of 4,781, 5,159 and 4,866 goals per 250 steps in their first 1,000 steps.
These runs count as not stalled only because they ended at step 10,000. On every
large map with dead ends, the number of PIBT's agents that had not moved for 100 steps grew over the
run, up to 6,511 of 10,000 on Paris\_1\_256 (Figure~\ref{fig:standing}). \ours{} served every agent on all six maps.

\subsection{Runtime}
\ours{} stays close to PIBT's speed. Over the 14 settings of
Table~\ref{tab:throughput}, one step of \ours{} took 1.21 times PIBT's time at the median, 
against 114 times for LaCAM and 8,845 times for RHCR. Although LaCAM and RHCR were run on a 
different machine, the magnitude of difference is still meaningful. With 10,000 agents a step took
14 to 62~ms (PIBT: 14 to 61~ms, on the same machine), and over all 20 settings the time per step
was 1.12 times PIBT's at the median. Thus, \ours{} is comparable or better even against search-based
solvers like LaCAM or RHCR at a fraction of the computation cost.

\subsection{Discussion}\label{sec:discussion}
\emph{Random goals leave most agents stuck.} Theorem~\ref{thm:lower} guarantees only that at least one agent
gets stuck at $c=-1$, and only at a goal across the hardest passage. However, results show a majority of agents
stuck at $c=0$ and even $c=2$ under PIBT with random goals (Table~\ref{tab:slack}a). This suggests that PIBT quickly reaches configurations
where a crossing of the hardest passage is required, without enough empty vertices there. Then getting empty vertices 
to the right locations requires multiple agents to move in coordination, which aimless push chains seldom achieve. 
LaCAM performs much better possibly because it searches over various PIBT configurations before
choosing the best one. This extra search might allow it to choose configurations where the push chains align
with the overall objective. In maps with bridges, backtracking and rearrangement might be essential
for consistent overall progress. This is consistent with the results in the benchmark maps, where despite having 
many extra vertices over $\law$, most methods still jam (Table~\ref{tab:throughput} and Figure~\ref{fig:standing}), 
possibly because pushing does not reliably move empty vertices to where
they are required.

\emph{Rearrangement as an essential component.} Crossing a full passage requires the top agent to move away
from its goal first. Planners which use PIBT usually plan one step and aim to always progress the top agent to 
ensure reachability. In lifelong runs, we conjecture that these planners eventually reach a configuration on maps with bridges 
where the top agent must backtrack, which these methods fail to do. However, stepping back is not enough.
LaCAM stalled on a warehouse map without bridges, where even PIBT did not stall. We traced it to LaCAM$^*$'s 
swap operation, where the top agent steps back to make way for another agent, but in the next step the planner
moves the top agent forward again leading to a livelock. So, stepping back has to be carried through to the end 
and with coordination with other agents. This is precisely what rearrangement ensures, the top agent returns to its 
original vertex with fewer agents blocking its way after each round (Lemma~\ref{lem:round}). 

LaCAM tackles rearrangement by an extensive search over configurations, but this has other drawbacks. LaCAM's search executes the cheapest plan it finds, which can 
serve the agent with the nearer goal first, in effect raising that agent's priority, and the search 
itself cannot find rearrangements beyond its horizon. In practice, LaCAM can find
plans in which both agents reach their goals, but only the first step of each plan is executed.
Then that agent receives a new goal, and the plan prioritises the earlier agent again, or moves the top agent back to 
its desired spot as shown above, which can starve other agents in addition to causing livelocks. This may also be why more
planning time did not help. RHCR performed the worst. Partially, it was because
the search timed out, but also because of its design. It accepts
plans that wait in front of another agent for its whole window, at every replanning, which leads to 
agents waiting indefinitely.

\emph{Short evaluations hide the failure.} PIBT's decline on the large maps starts late (Figure~\ref{fig:time}, where the dashed line on Paris\_1\_256
marks step 2,500). An
evaluation that ends after 1,000 steps, as in the public configurations of guidance graph
optimization (GGO)~\cite{ZhangGGO24}, or after 2,500 to 3,200 steps, as in SILLM~\cite{JiangSILLM25}, would not have shown it in
our runs. Thus, these evaluations may not truly reflect lifelong throughput and should run long 
enough to show whether progress is 
stable over time.

\emph{\ours{} as a replacement for PIBT.} \ours{} departs from PIBT only
when a round starts ($k\ge 1$), and otherwise it matches PIBT exactly. So, the difference in computational
cost against PIBT is small. It can replace PIBT as a one-step planner at little extra cost, but with a lifelong
reachability guarantee. However, further work is required to properly integrate it with solvers like LaCAM and GGO, 
which were built on PIBT.

\subsection{Limitations}
The guarantee bounds when every agent arrives, not the throughput. Trees are the worst case:
almost no agent can pass another, so progress comes mostly from the \topag{}'s turns, and on
maze-128-128-1 at the highest density 5,361 of 6,000 agents were not served within 10,000 steps
although \ours{} never stalled; on room-64-64-8 and maze-32-32-4 its throughput also falls over a
run. Like PIBT, \ours{} plans one step ahead, and search-based solvers reach more goals per step
where they do not stall (LaCAM at the middle density of three grids), at a much higher
cost per step; using the rearrangement inside them is left for future work. The baselines ran on
fewer runs (3 per setting) and on a different machine, so their cost ratios are approximate.
The guarantee assumes synchronous moves of one cell per step; delays in execution and structured
task sequences were not studied.

\section{Conclusion}
\looseness=-1 We present \ours{}, a one-step planner that extends the reachability guarantee of PIBT to maps with bridges by routing
empty vertices into blocked passages. We prove that it brings every agent to every goal on any
connected graph with at least $\law$ empty vertices, and that no method can guarantee this with fewer in the lifelong setting. 
We compare \ours{} with PIBT, LaCAM and RHCR and show that \ours{} does not stall while the baselines stall in many settings. 
Further, it matches or exceeds PIBT's throughput in all settings, and exceeds LaCAM's in 9 of 12 settings, with at least 85\% of it in the others.
Thus, \ours{} extends PIBT's guarantee and throughput, while being comparable in speed by taking a median of 1.12 times PIBT per step. 
Future work includes integrating \ours{} with other state-of-the-art solvers like Guidance Graph Optimization~\cite{ZhangGGO24} 
and SILLM~\cite{JiangSILLM25}, search-based methods like LaCAM, and letting several agents rearrange at the same time.

\section*{Use of AI Assistance}
An AI assistant (Claude, Anthropic) was used extensively in this work to write and test code, run and analyse
experiments, make figures, search the literature, draft and check the proofs, and edit the text. The author directed
the work and takes full responsibility for all content.

\bibliography{refs}

\appendix
\section{Experimental Details}\label{app:setup}
\begin{figure}[t]
\centering
\includegraphics{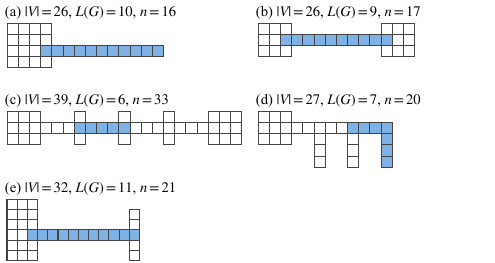}
\caption{The five hand-built graphs as grids, where each square is a vertex. A passage with $\ell(s)=\law$ is
marked in blue, and $n$ is the number of agents at $c=0$.}
\label{fig:hard}
\end{figure}

\paragraph{Instances.} The code, graphs, starts and goals are available at \url{https://github.com/manitistaken/evr-pibt}.
A graph is skipped at a value of $c$ if $|V|-\law-c$ leaves no agent. In 840 of the 53,100 runs with $c\ge0$ there is
only one agent. LaCAM and RHCR read only grids, so their small-graph instances are drawn from the 688 graphs that can be laid out
on a grid. Figure~\ref{fig:hard} shows the hand-built graphs.

\paragraph{LaCAM.} We use the public code of Lifelong LaCAM~\cite{AritaOkumura26} with its default settings, where local
guidance is off and the swap operation of LaCAM$^*$~\cite{OkumuraLaCAMstar23} is on. We changed one line. The code
recomputes the tie-break between agents of equal priority at every step, so the highest-priority agent can keep changing, and even its PIBT stalled
on a map without bridges. We keep the tie-break fixed, as PIBT prescribes~\cite{OkumuraPIBT22}. LaCAM still stalled on
warehouse-10-20-10-2-1, which has no bridges. In the run we traced, this was due to the swap, where the \topag{} steps back for an agent facing
it and then forward again, forever. Without the swap, that run did not stall, but LaCAM still stalled in 6 of 9 runs on
maze-32-32-2 and random-32-32-20.

\paragraph{RHCR.} We use the public code of RHCR~\cite{LiRHCR21} and corrected one error. After a search timed out, its repair step
allowed two agents to swap across an edge. On the hand-built graphs, 6 of its 100 runs reached the time cap and are counted over the steps
they reached.

\paragraph{Benchmark maps.} Table~\ref{tab:law} gives $\law$ for the 33 maps of the benchmark.

\begin{table}[t]
\centering\footnotesize
\caption{The reachability law (Eq.~\ref{eq:empty-law}) on the 33 maps of the MovingAI benchmark, ordered by
$\law$, on the largest connected region of each map (Berlin\_1\_256, w\_woundedcoast,
Paris\_1\_256 and Boston\_0\_256 have 660, 236, 144 and 117 free cells outside it). Dead ends:
passages with an end of degree one; longest $|s|$: edges of the longest passage; max.\ density:
$1-\law/|V|$, the highest density at which Theorem~\ref{thm:sufficiency} applies. On the maps with
$\law=0$ every edge lies on a cycle, so PIBT's own condition holds.}
\setlength{\tabcolsep}{3pt}
\resizebox{\columnwidth}{!}{%
\begin{tabular}{@{}lrrrrr@{}}
\toprule
Map & $|V|$ & dead ends & longest $|s|$ & $\law$ & max.\ density \\
\midrule
empty-16-16 & 256 & 0 & 0 & 0 & 100.00\% \\
empty-32-32 & 1,024 & 0 & 0 & 0 & 100.00\% \\
empty-48-48 & 2,304 & 0 & 0 & 0 & 100.00\% \\
empty-8-8 & 64 & 0 & 0 & 0 & 100.00\% \\
maze-128-128-10 & 14,818 & 0 & 0 & 0 & 100.00\% \\
warehouse-10-20-10-2-1 & 5,699 & 0 & 0 & 0 & 100.00\% \\
warehouse-10-20-10-2-2 & 9,776 & 0 & 0 & 0 & 100.00\% \\
warehouse-20-40-10-2-1 & 22,599 & 0 & 0 & 0 & 100.00\% \\
warehouse-20-40-10-2-2 & 38,756 & 0 & 0 & 0 & 100.00\% \\
random-32-32-10 & 922 & 7 & 1 & 1 & 99.89\% \\
random-32-32-20 & 819 & 20 & 1 & 1 & 99.88\% \\
random-64-64-10 & 3,687 & 22 & 2 & 2 & 99.95\% \\
room-32-32-4 & 682 & 16 & 2 & 2 & 99.71\% \\
room-64-64-16 & 3,646 & 12 & 2 & 2 & 99.95\% \\
room-64-64-8 & 3,232 & 14 & 2 & 2 & 99.94\% \\
den312d & 2,445 & 22 & 3 & 3 & 99.88\% \\
den520d & 28,178 & 48 & 3 & 3 & 99.99\% \\
ht\_chantry & 7,461 & 15 & 3 & 3 & 99.96\% \\
random-64-64-20 & 3,270 & 94 & 4 & 4 & 99.88\% \\
w\_woundedcoast & 33,784 & 51 & 4 & 4 & 99.99\% \\
Berlin\_1\_256 & 46,880 & 61 & 5 & 5 & 99.99\% \\
lak303d & 14,784 & 97 & 5 & 5 & 99.97\% \\
ost003d & 13,214 & 73 & 5 & 5 & 99.96\% \\
ht\_mansion\_n & 8,959 & 35 & 5 & 6 & 99.93\% \\
Boston\_0\_256 & 47,651 & 193 & 7 & 7 & 99.99\% \\
maze-32-32-2 & 666 & 4 & 7 & 7 & 98.95\% \\
Paris\_1\_256 & 47,096 & 206 & 8 & 8 & 99.98\% \\
brc202d & 43,151 & 234 & 8 & 8 & 99.98\% \\
lt\_gallowstemplar\_n & 10,021 & 20 & 9 & 9 & 99.91\% \\
orz900d & 96,603 & 249 & 11 & 11 & 99.99\% \\
maze-32-32-4 & 790 & 3 & 17 & 17 & 97.85\% \\
maze-128-128-2 & 10,858 & 15 & 20 & 20 & 99.82\% \\
maze-128-128-1 & 8,191 & 755 & 64 & 66 & 99.19\% \\
\bottomrule
\end{tabular}}
\label{tab:law}
\end{table}
\end{document}